\documentclass[conference,9pt,letterpaper]{IEEEtran}
\usepackage{cite}
\usepackage{amsmath,amssymb,amsfonts}
\usepackage{graphicx}
\usepackage{booktabs,array,tabularx,makecell}
\usepackage{textcomp}
\usepackage{hyperref}
\hypersetup{
  hidelinks,
  pdfauthor={Hyunsuk Lee  Lee, Donghyeok Chae, Pyoengsik Kim, Wooihn Ban, Unsang Park, Sungwook Kim, Wonjun Yu, Juho Kim, Hwiryong Kim, Semin Park, and Taigon Song},
  pdftitle={Mean-Normalized Spatial Learning for Cross-Technology IR-Drop Prediction}
}
\newcommand{\EA}[1]{\left\langle #1\right\rangle_A}
\newcommand{\Pzero}{P_{0,A}}
\newcommand{\Pone}{P_{1,A}}
\newcommand{\sg}{\operatorname{sg}}
\newcommand{\spplus}{\operatorname{Softplus}}
\newcommand{\clip}{\operatorname{clip}}

\newcommand{\safeincludegraphics}[3][width=\columnwidth]{%
  \IfFileExists{#2}{%
    \includegraphics[#1]{#2}%
  }{%
    \fbox{\parbox{0.94\linewidth}{\centering
      \vspace*{1.0cm}
      \textbf{Figure Placeholder}\\[4pt]
      \nolinkurl{#2}\\[2pt]
      \small\textit{#3}
      \vspace{1.0cm}
    }}%
  }%
}
\begin{document}
\title{Mean-Normalized Spatial Learning for Cross-Technology IR-Drop Prediction}
\author{
\IEEEauthorblockN{
  Hyunsuk Lee \IEEEauthorrefmark{1},
  Donghyeok Chae\IEEEauthorrefmark{1},
  Pyoengsik Kim\IEEEauthorrefmark{1},
  Wooihn Ban\IEEEauthorrefmark{1},
  Unsang Park\IEEEauthorrefmark{1}\IEEEauthorrefmark{3},
  Sungwook Kim\IEEEauthorrefmark{1},\\
  Wonjun Yu\IEEEauthorrefmark{1},
  Juho Kim\IEEEauthorrefmark{1},
  Hwiryong Kim\IEEEauthorrefmark{2},
  Semin Park\IEEEauthorrefmark{2}, and
  Taigon Song\IEEEauthorrefmark{2}
}
\IEEEauthorblockA{
  \IEEEauthorrefmark{1}Department of Computer Science and Engineering,
  Sogang University, Seoul, South Korea\\
  Email: \{lhs0920, qaz0297, wooihnbahn, unsangpark,
  ksw1223wsk, jhkim\}@sogang.ac.kr,
  kps9755@naver.com, dbdnjswns20@gmail.com
}
\IEEEauthorblockA{
  \IEEEauthorrefmark{2}School of Electronic and Electrical Engineering,
  Kyungpook National University, Daegu, South Korea\\
  Email: \{tgb0221, seminpark1019, tsong\}@knu.ac.kr
}
\IEEEauthorblockA{
  \IEEEauthorrefmark{3}Corresponding author:
  Unsang Park (unsangpark@sogang.ac.kr)
}
}
\maketitle
\thispagestyle{plain}
\pagestyle{plain}
\begin{abstract}
Generating static IR-drop labels for a new technology node requires physical implementation and power-grid analysis. Mean-Normalized Spatial Network (MNS-Net) estimates the active-region mean drop by correcting a hypothetical IR-drop reference. Its spatial network predicts each location's drop as a multiple of that mean. We apply the 5-nm model without refitting to 3-nm implementations of two circuit families used in training. On 59 RedHawk-labeled configurations spanning 12 layouts, MNS-Net averages 2.023~mV mean absolute error and 0.850 hotspot F1 across three training seeds, outperforming five adapted baselines on both metrics. Hotspot refinement improves detection of each chip's highest-drop regions but increases voltage error.
\end{abstract}

\section{Introduction}\label{sec:introduction}
A new technology node can change both the magnitude of static IR drop in a power delivery network (PDN) and where the largest drops occur. Obtaining voltage labels requires physical implementation and power-grid analysis~\cite{chhabria2021iredge,liu2024cfirstnet}. With few circuits and nodes represented in public datasets~\cite{chhabria2021began,chai2022circuitnet}, reusing a predictor across nodes would be valuable even for familiar circuit families.

\begin{figure}[t]
\centering
\safeincludegraphics[width=\columnwidth]{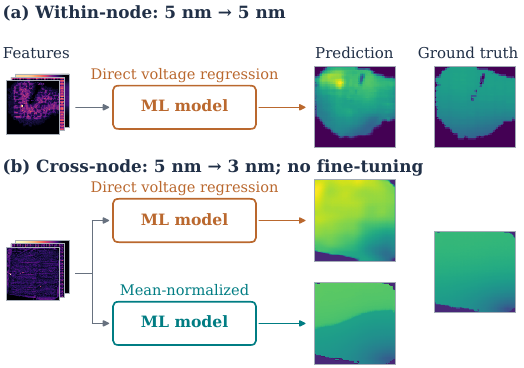}{CFIRSTNET and MNS-Net predictions on 5-nm and 3-nm layouts.}
\caption{CFIRSTNET predictions for (a) a held-out 5-nm configuration (case 98) and (b) a 3-nm configuration (case 8022). Panel (b) also shows MNS-Net. Each panel uses one mV scale for its predictions and ground truth.}
\label{fig:motivation}
\end{figure}

CFIRSTNET derives wire resistance, resistive distance, and layer-wise hypothetical IR drop (HIRD) from the netlist~\cite{liu2024cfirstnet}. WACA-UNet uses two stages of weakness-aware channel attention (WACA) to recover sparse resistance cues that dense HIRD features can obscure~\cite{seo2025waca}. Both networks predict local voltage drops directly on the ICCAD-2023 benchmark. Each spatial predictor must therefore learn the average drop across a layout as well as the differences between locations. Estimating that average can be difficult at a new node. In Fig.~\ref{fig:motivation}(b), for example, the adapted CFIRSTNET predicts larger drops than the ground truth (GT) across much of the 3-nm layout.

\begin{figure*}[t]
\centering
\safeincludegraphics[width=\textwidth]{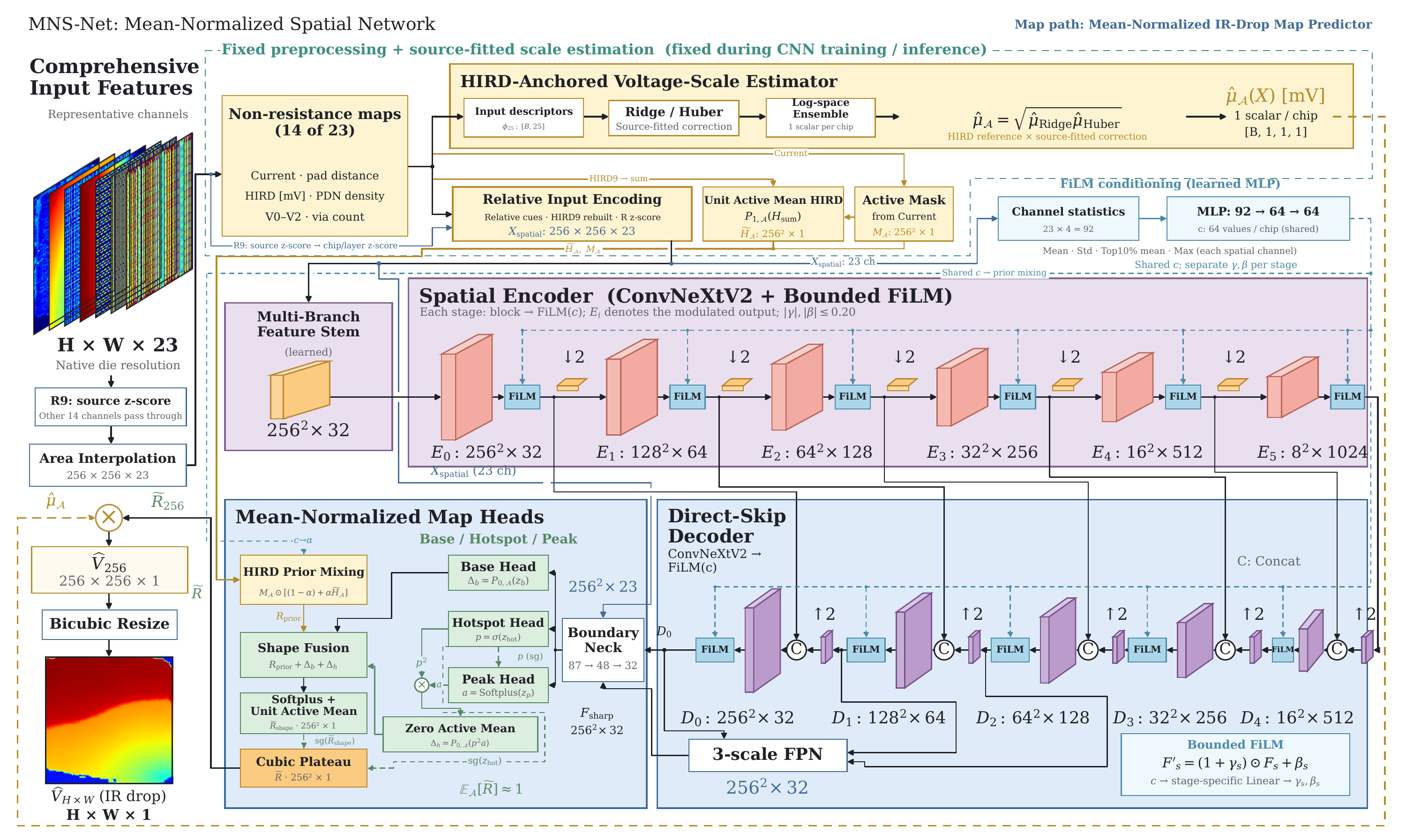}{MNS-Net dual-path architecture overview.}
\caption{The scale path estimates the active-region mean drop $\widehat\mu_A$ in mV. The spatial path predicts the relative map $\widetilde R$ with unit active-region mean. Their product gives the model-grid voltage map in~\eqref{eq:decomposition}. Bicubic interpolation restores the native resolution.}
\label{fig:architecture}
\end{figure*}

On a fixed resistive grid, doubling all load currents doubles the mean drop over a given region while preserving each location's drop relative to that mean. MNS-Net builds this distinction into its two prediction paths (Fig.~\ref{fig:architecture}). A regressor fitted on the source node corrects the HIRD mean to estimate the active-region mean drop in mV. The spatial network uses within-chip contrasts and weakness-aware attention to predict each location's drop as a multiple of that mean. We normalize the refined map to unit active-region mean, then multiply it by the estimated mean to recover the voltage map in mV. This lets the spatial network sharpen hotspots while the regressor sets the mean drop on the model grid.

We evaluate this design on 59 configurations of 12 base layouts at 3~nm. Both circuit families, VM256 and JPEG, appear in 5-nm training. We selected checkpoints by 5-nm validation F1 and inspected the 3-nm results during development. We use \emph{zero-shot} to mean that we apply the fitted 5-nm regressor and network at 3~nm without updating either.

\noindent\textbf{Contributions}
\begin{enumerate}
\item \textit{Mean-normalized voltage prediction.} We predict voltage drop as the product of an estimated active-region mean and a relative map whose mean over that region is one. With the backbone, inputs, and voltage loss held fixed, this factorization reduces mean absolute error (MAE) by 39.1\% relative to direct regression (Table~\ref{tab:retrained}(A)).
\item \textit{Benchmarks for cross-node evaluation.} We implement public register-transfer level (RTL) designs at 5 and 3~nm, generate additional artificial circuits at 5~nm, and label the layouts with RedHawk. On the 3-nm configurations, MNS-Net averages 2.023~mV MAE and 0.850 hotspot F1 across three seeds. The strongest adapted baselines reach 3.520~mV MAE (WACA-UNet) and 0.692 F1 (CFIRSTNET).
\item \textit{Spatial learning and hotspot refinement.} At the same estimated mean, the learned map (seed 2300) yields 19.6\% lower MAE than rescaled WACA-UNet and 70.1\% lower MAE than normalized HIRD. Plateau, the final hotspot-refinement stage, improves relative hotspot F1. The pre-Plateau map gives lower voltage error and higher recall at all four fixed voltage thresholds (Section~\ref{sec:results}).
\end{enumerate}

\section{Related Work}\label{sec:related}
\subsection{Learned IR-Drop Prediction}
IREDGe predicts IR drop from layout maps~\cite{chhabria2021iredge}. Spatial and channel attention~\cite{oktay2018attention,woo2018cbam} help models select features and use layout context~\cite{zhang2025limited,chen2024global}. Other approaches refine a numerical voltage estimate~\cite{liu2024cgiaff,guo2025irfusion} or represent circuit topology using graphs and point clouds~\cite{guo2025irgnn,ma2025lmmir}.

\subsection{Benchmarks and Data Construction}
ICCAD-2023 Problem C provides a Nangate 45-nm benchmark~\cite{kadagala2023contest}. BeGAN can generate PDNs across processes~\cite{chhabria2021began}, including ASAP7~\cite{clark2016asap7} and SkyWater 130-nm HD~\cite{skywaterhd}. CircuitNet-N28 provides labels from RISC-V circuits implemented at 28~nm~\cite{chai2022circuitnet}. DALI-PD uses diffusion to synthesize layout heatmaps~\cite{wu2026dalipd}, while artificial netlists can be placed and routed to generate benchmarks~\cite{kim2023realistic,kahng2012gatesizing}. We use public RTL to implement the same circuit families at 5 and 3~nm and supplement the 5-nm training set with artificial circuits.

\subsection{Transfer Between Designs and Technologies}
Fine-tuning on real designs can reduce the number of labels needed after training on synthetic data~\cite{zhang2025limited,liu2024cgiaff}. Lan et al.~\cite{lan2025robust} combine layer-wise PDN maps, a GRU-U-Net, and physically guided scaling augmentation with multi-technology pretraining and fine-tuning on a few labeled target circuits. Our approach fits the voltage estimator and spatial predictor on the source node and applies both directly to target-node inputs.

\section{Proposed Method}\label{sec:method}
\subsection{Separating Voltage Scale from Spatial Shape}
For a linear resistive PDN with equipotential supply pads, the conductance matrix $G$ relates voltage drops $v$ to currents $i$ through $Gv=i$~\cite{liu2024cfirstnet}. With fixed topology and boundaries, uniformly scaling resistances by $a$ and currents by $b$ gives $v'=abv$. The factor $ab$ thus appears in the mean drop over a fixed region and cancels from the ratio of each local drop to that mean. In MNS-Net (Fig.~\ref{fig:architecture}), an HIRD-based regressor estimates the mean from absolute electrical quantities. A convolutional neural network (CNN) learns the local ratios from within-chip contrasts, allowing the spatial pattern to vary with the layout.

The 23 inputs comprise 14 non-resistance maps and nine resistance maps. The first group contains nine HIRD maps and one map each for current, pad distance, PDN density, V0--V2, and via count. Current above 1~nA defines $M_A$, which defaults to the full grid below 5\% coverage. With $\EA{q}=\sum_pM_A(p)q(p)/\sum_pM_A(p)$, we predict
\begin{equation}
\widehat V_{256}=\widehat\mu_A(X)\widetilde R,
\qquad \EA{\widetilde R}\approx1.
\label{eq:decomposition}
\end{equation}
We fix the scale of this product with two projections.
\begin{equation}
\Pzero(q)=M_A\odot(q-\EA{q}),\quad
\Pone(q)=\frac{M_A\odot q}{\EA{q}+\epsilon}.
\label{eq:projections}
\end{equation}
$\Pzero$ centers residuals within $M_A$. In $\Pone$, the denominator offset $\epsilon=10^{-6}$ (in the units of $q$) prevents division by zero. Up to this offset, refinement preserves the model-grid mean $\widehat\mu_A$.

\subsection{HIRD-Anchored Voltage-Scale Estimator}
The HIRD mean $\overline H_A=\EA{H}$, where $H\equiv H_{\mathrm{sum}}=\sum_{l=0}^{8}H_l$, provides a reference in mV. We learn its multiplicative correction from source labels. Write $\bar Z=\EA{Z}$, $\ell_d(x)=\log(x+d)$, $T_{q,d}(Z)=\ell_d(Q_q(Z))-\ell_d(\bar Z)$, and \mbox{$C_d(Z)=\sqrt{\EA{(Z-\bar Z)^2}+10^{-8}}/(\bar Z+d)$}. Our descriptors capture electrical scale, supply geometry, and load distribution.
\[
\begin{aligned}
\phi_{25}=\big[&1,\ell_e(\bar I)-\ell_e(\bar H),T_{.90,e}(H),\\
&T_{.99,e}(H),T_{.50,e}(H),C_e(H),\\
&\bar H_6/(\bar H+e),\textstyle\sum_{l=0}^{4}\bar H_l/(\bar H+e),\\
&\ell_e(\bar D),T_{.95,e}(D),\ell_e(D_{\max}),\ell_e(\bar P),\\
&T_{.10,.001}(P),C_{.001}(P),\ell_e(\bar N),\ell_{.01}(\bar B),f,\\
&T_{.90,e}(I),T_{.99,e}(I),K(I,D),K(I,P^{-}),\\
&K(I,H),K(D,H),J_{17},J_{65}\big]^{\mathsf T}.
\end{aligned}
\]
On the nonnegative $256^2$ maps, current $I$, summed HIRD $H$, and pad distance $D$ use units of 0.1~$\mu$A, mV, and $\mu$m. $P,N,B$ denote PDN density, via count, and V0--V2 in dataset units. We use $e=\epsilon_H=10^{-4}$, full-grid maximum $D_{\max}$, and active fraction $f$ before fallback. $Q_q$ selects the $k$th largest of $n$ values, using active pixels or the full grid if fewer than 16 qualify. We clip $k=\operatorname{round}((1-q)n)+1$ to $[1,n]$ and use $Q_{.10}(P)=-Q_{.90}(-P)$.

With $K(U,V)=\log\clip(\EA{UV}/[(\bar U+10^{-5})(\bar V+10^{-5})],0.2,5)$ and $P^{-}=1/\max(P,0.05)$, $K(I,D)$ captures load far from pads and $K(I,P^{-})$ load in sparse PDN regions. We measure current clustering with $J_s=\log\clip(\EA{I\operatorname{AvgPool}_s(I)}/(\bar I+10^{-5})^2,0.2,10)$ using reflection padding.

Ridge and Huber regress $\log\mu_A^{\mathrm{GT}}-\log(\overline H_A+\epsilon_H)$, with Huber downweighting large residuals. We select regularization by leaving out one source size group $\operatorname{round}\sqrt{H_{\mathrm{native}}W_{\mathrm{native}}}$ per fold. Each fold balances total base weight across source subsets and standardizes descriptors. After undoing standardization, we shift the intercept by the log of the base-weighted mean GT-to-prediction ratio. The combined fit is
\begin{equation}
\begin{aligned}
\overline w&=(w_{\mathrm{Ridge}}+w_{\mathrm{Huber}})/2,\\
\widehat\mu_A&=\exp\!\left[\clip\!\left(
\log(\overline H_A+\epsilon_H)+\overline w^{\mathsf T}\phi_{25},-4,5\right)\right].
\end{aligned}
\label{eq:ensemble}
\end{equation}
Before clipping, this is the geometric mean of the corrected estimates. The estimator stays fixed during CNN training and inference.

\subsection{Mean-Normalized IR-Drop Map Predictor}\label{sec:map-predictor}
\textit{Relative encoding.} We divide current by its active 99th percentile (floored at $10^{-4}$ in the units of $I$) and clip to $[0,3]$. Pad distance, PDN density, V0--V2, and via count use full-grid min--max scaling with $10^{-6}$ added to the range. The 5-nm extractor records the grid Manhattan distance from each lower via to the nearest designated upper via in V0--V2. Per-layer resistance z-scores use each chip's population standard deviation (floor $10^{-3}$ in source-standardized units) and are clipped to $[-5,5]$.

Of the nine HIRD inputs, two encode $H$ as its min--max map $U$ and its active z-score clipped to $[-4,4]$. Three channels divide $H_8$, $H_6$, and the remaining layers' sum by $\max(\max H,10^{-4}\,\mathrm{mV})$. Two subtract zero-padded $7\times7$ and $15\times15$ box averages from $U$. The last two are $0.5\clip(\widetilde H_A,0,4)$ and $M_A$. The prior $\widetilde H_A=\Pone(H+10^{-6})$ also bypasses the backbone to initialize refinement.

\textit{Local features and chip context.} The four stem branches output 16 channels for current and HIRD, 16 for resistance, 8 for PDN density with V0--V2 and via count, and 8 for pad distance. Resistance features gate the current and HIRD features before fusion. A projected shortcut carries all 23 inputs.

For each channel we pool the mean, population standard deviation, top-10\% mean, and maximum across the grid. A $92\to64\to64$ multilayer perceptron (MLP) maps these statistics to $c$, with layer normalization and GELU after each linear layer. Feature-wise linear modulation (FiLM)~\cite{perez2018film} then sets spatially shared channel gains and offsets at each stage.
\begin{equation}
F'_s=(1+\gamma_s)\odot F_s+\beta_s,\quad
(\gamma_s,\beta_s)=0.20\tanh(W_sc+b_s).
\label{eq:film}
\end{equation}
FiLM starts at identity. The ConvNeXtV2 encoder~\cite{woo2023convnextv2} integrates wider neighborhoods. The decoder restores resolution using direct skips from the modulated encoder~\cite{ronneberger2015unet}. A feature pyramid network (FPN)~\cite{lin2017fpn} combines $D_0,D_1,D_2$. The boundary neck fuses the FPN output, $D_0$, and the inputs using weakness-aware attention~\cite{seo2025waca}. The resulting $F_{\mathrm{sharp}}$ feeds the prediction heads. Auxiliary heads supervise the $128^2$ and $64^2$ maps.

\subsection{Mean-Preserving Spatial Refinement}
A chip-specific weight $\alpha=\sigma(a(c))$ blends uniform and HIRD priors. Base fits the broad pattern, Hotspot predicts where to apply a correction through $p_h=\sigma(z_h)$, and Peak predicts its amplitude $a_p=\spplus(f_{\mathrm{peak}}[F_{\mathrm{sharp}},\sg(p_h)])$. Here $\sg$ denotes stop-gradient.
\begin{equation}
\begin{aligned}
R_{\mathrm{prior}}&=M_A\odot[(1-\alpha)+\alpha\widetilde H_A],\\
\Delta_b&=\Pzero(f_{\mathrm{base}}(F_{\mathrm{sharp}})),\qquad
\Delta_h=\Pzero(p_h^2\odot a_p),\\
\widetilde R_{\mathrm{shape}}&=\Pone\big(\spplus_{\beta=4}
(R_{\mathrm{prior}}+\Delta_b+\Delta_h)\big).
\end{aligned}
\label{eq:shape}
\end{equation}
The squared gate favors confident locations and passes gradients. Peak takes a detached gate. Separate supervision trains $R_{\mathrm{base}}=\Pone(\spplus_{\beta=4}(R_{\mathrm{prior}}+\Delta_b))$ to fit the broad pattern.

Peak learns an additive correction at the GT mean. Cubic Plateau rescales confident hotspots using voltage errors at the estimated mean. To isolate its gradients, we detach $R_s=\sg(\widetilde R_{\mathrm{shape}})$ and $z_s=\sg(z_h)$ before computing the gain.
\begin{equation}
\begin{aligned}
g&=M_A\odot\operatorname{ReLU}(\tanh(z_s/2))^3,\\
\eta&=(1-m)_+\,\cdot\,\spplus\big(-\spplus(\theta_m)m\\
&\hspace{20mm}+w_1\log r_{\max}+w_2\log r_{\mathrm{hot}}+b\big),\\
\widetilde R&=\Pone\big(R_s\odot(1+\eta g)\big).
\end{aligned}
\label{eq:plateau}
\end{equation}
Here $m=\EA{R_s\odot g}$, $r_{\max}=\max(1,\max_pR_s(p))$, and $r_{\mathrm{hot}}=\max(1,\sum_pR_sg/\max(\sum_pg,10^{-4}))$. Plateau learns $\theta_m,w_1,w_2,b$. At unit mean, neglecting stabilizers, the local multiplier is $(1+\eta g)/(1+\eta m)$. For $\eta>0$, locations with $g>m$ gain amplitude at the expense of those with $g<m$. Table~\ref{tab:head_readouts} measures the effect on hotspot detection and voltage error.

\subsection{Training and Inference}
At unit mean, $\EA{\widehat V-V^{\mathrm{GT}}}=\widehat\mu_A-\mu_A^{\mathrm{GT}}$. GT-mean supervision keeps this scalar error out of spatial learning. For $y=V^{\mathrm{GT}}/V_{\mathrm{ref}}$ and $\mu_y=\EA{y}$, we use
\begin{equation}
R_{\mathrm{GT}}=\frac{M_A\odot y}{\mu_y+\epsilon_y},\quad
 y_{\mathrm{shape}}=\mu_y\widetilde R_{\mathrm{shape}},\quad
 y_{\mathrm{base}}=\mu_yR_{\mathrm{base}}.
\label{eq:targets}
\end{equation}
The denominator offset $\epsilon_y=10^{-5}$ is dimensionless ($0.35\,\mu$V at $V_{\mathrm{ref}}=35$~mV). Only source training uses GT means. Inference uses $\widehat\mu_A$. The loss is
\begin{equation}
\begin{aligned}
\mathcal L_{\mathrm{shape}}&=\mathcal L_{\mathrm{rec}}
+0.6\mathcal L_{\mathrm{dim}}+\mathcal L_{\mathrm{seg}}+\mathcal L_{\mathrm{aux}},\\
\mathcal L&=\mathcal L_{\mathrm{shape}}
+\omega(t)\rho_B\mathcal L_{\mathrm{volt}}.
\end{aligned}
\label{eq:training}
\end{equation}
In~\eqref{eq:training}, $t$ is the zero-based training epoch and $\rho_B$ the eligible batch fraction. The ramp $\omega(t)=\clip((t-8)/32,0,1)$ starts at zero at $t=8$ and reaches one at $t=40$. $\mathcal L_{\mathrm{rec}}$ weights SSIM, L1, relative L1, and focal frequency losses by $1,0.8,0.25,0.1$, respectively. Relative L1 divides each case's L1 by $\max(\max y,0.03)$. $\mathcal L_{\mathrm{dim}}$ weights active-region L1, horizontal and vertical first-difference L1 (summed), and L1 between top-1\% means by $0.50,0.25,0.25$. At $0.90\max y$, segmentation combines focal binary cross-entropy, soft Dice, and a first-difference boundary loss. Auxiliary terms supervise Base, intermediate maps, tails, and case statistics. A log-mean penalty limits amplitude drift before normalization.

$\mathcal L_{\mathrm{volt}}$ compares $(\widehat\mu_A/V_{\mathrm{ref}})\widetilde R$ with $y$. Active-region L1, hotspot L1, soft F1 loss, and shortfall below $0.90\max y$ at GT hotspots have weights $0.59,0.35,0.70,0.52$. The L1 and shortfall terms divide by $\max(\max y,10^{-4})$. Soft F1 uses 88, 90, and 92\% of the GT peak. Only Plateau receives this gradient. All source cases train the backbone. Voltage supervision excludes the 361-case artificial subset and requires both active means above 0.05~mV.

We evaluate native-resolution maps after bicubic restoration without clipping.

\section{Datasets and Experimental Setup}\label{sec:dataset}
\subsection{Circuits and Layouts}
For the OpenSource Circuit Benchmark, we synthesized OpenCores RTL~\cite{opencores} with Design Compiler and implemented the circuits with IC Compiler II. For the Artificial Circuit Benchmark, NetGen supplied gate-level netlists~\cite{kim2023realistic,kahng2012gatesizing}. RedHawk produced the voltage labels for the i3d 5-nm FinFET and 3-nm NSFET implementations at a supply voltage of 0.7~V.

Artificial circuit generation varied instance and I/O counts, net degree and extent, topological order, combinational-cell ratio, PDN mesh, and supply placement. We used all 1,441 artificial samples to train the spatial CNN. Table~\ref{tab:circuits} reports circuit statistics for 361 of these samples (175 Art.-20k and 186 Art.-30k). The mean GT drop over the full grid spans 0.055--87.797~mV in the 1,460 training samples and 1.508--39.556~mV in the 3-nm set.
\begin{table}[tbp]
\caption{Selected circuit statistics. Cell, net, and pin counts are in $10^3$.}
\label{tab:circuits}
\centering
\fontsize{8}{9.5}\selectfont
\setlength{\tabcolsep}{1.8pt}
\begin{tabular}{@{}lrrrrr@{}}
\toprule
Circuit & $n$ & Cells & Nets$^{\dagger}$ & Pins & Rows\\
\midrule
\multicolumn{6}{@{}l}{\textit{5-nm training}}\\
VM256 & 11 & 146.5--175.7 & 165.7--196.6 & 579.3--626.3 & 892--968\\
JPEG & 8 & 272.6--281.9 & 296.8--306.0 & 912.2--930.5 & 1,234--1,235\\
Art.-20k & 175 & 25.6--61.5 & 30.3--68.5 & 91.2--193.6 & 332--448\\
Art.-30k & 186 & 48.5--81.0 & 55.1--88.8 & 153.2--252.6 & 409--515\\
\midrule
\multicolumn{6}{@{}l}{\textit{5-nm validation}}\\
VM256 & 1 & 175.2 & 196.0 & 625.2 & 968\\
AES & 12 & 11.7--11.8 & 12.0--12.1 & 38.5--38.7 & 307\\
DES & 12 & 14.5--15.5 & 14.6--15.6 & 48.5--50.4 & 307\\
JPEG & 4 & 282.1--284.5 & 306.2--308.7 & 931.0--935.8 & 1,235\\
\midrule
\multicolumn{6}{@{}l}{\textit{3-nm evaluation}}\\
VM256 & 30 & 148.8--157.0 & 171.3--179.5 & 570.4--586.7 & 881--974\\
JPEG & 29 & 295.1--315.1 & 325.2--345.2 & 961.2--1001.3 & 1,117--1,235\\
\bottomrule
\end{tabular}
\par\smallskip
\begin{minipage}{\columnwidth}\fontsize{7.5}{9}\selectfont
Cell/net/pin counts are rounded to $0.1\times10^3$; $n$ and rows are unscaled.
$^{\dagger}$PG denotes power and ground. Net counts include PG nets. Pin counts exclude PG pins. Art. denotes artificial circuits. The 20k and 30k labels identify source groups.
Artificial statistics cover a 361-sample subset.
\end{minipage}
\end{table}

The 12 target layouts cover two circuit families, two utilization levels, and three PDN meshes. Five supply placements per layout give 60 possible configurations. The 59 available configurations comprise 30 VM256 and 29 JPEG cases. We report results by family and group configurations by layout when estimating uncertainty.

\subsection{Splits, Fitting, and Model Selection}
For transfer from 5 to 3~nm, the source split contains 1,460 training samples (19 OpenSource and 1,441 artificial) and 29 validation samples. An independent within-node experiment at 5~nm uses 1,321 training samples (24 OpenSource and 1,297 artificial), 10 validation samples, and 14 held-out OpenSource configurations. Each experiment fits its own models and preprocessing and selects checkpoints by source-validation F1. Ground-truth arrays are distinct across splits, although some current maps recur between training and validation or within-node testing.

We resize the inputs to $256^2$ by area interpolation. For the transfer experiment, we fit the input statistics on the 19 OpenSource training samples. The mean estimator uses 1,097 samples. Its fitting procedure excludes the documented 361-sample artificial subset by its dataset flag and two cases with $\log(\overline H_A+10^{-4})\leq-8$ (HIRD in mV). The spatial predictor uses all 1,460 samples. We normalize training voltages by $V_{\mathrm{ref}}=35$~mV and train for 500 epochs with AdamW, a learning rate of $5\times10^{-4}$, weight decay of $10^{-3}$, a batch size of four, cosine scheduling, and gradient clipping at 1.0. We use FP32 throughout without exponential weight averaging. Seeds 2300, 2301, and 2302 share the same split.

All models receive circuit, layout, and current features in the same nine-layer ordering. An extraction-layer mismatch omits v9 from the archived 3-nm via map used by all methods.

\subsection{Metrics and Baselines}
We compute MAE on each native grid and average the case means. For relative hotspot detection, we threshold both maps at $\tau_i=0.90\max_pV_i^{\mathrm{GT}}(p)$ and average precision, recall, and F1 over cases. We also evaluate four prespecified absolute thresholds. At 0.7~V, 1\%, 2\%, 3\%, and 5\% of supply correspond to 7, 14, 21, and 35~mV. These values probe sensitivity across voltage levels. The 35-mV training normalizer was chosen separately, and design-specific signoff limits were unavailable.

For each absolute threshold, we average recall and voltage shortfall over cases with GT violations. Shortfall is $\max(V^{\mathrm{GT}}-\widehat V,0)$ on violating pixels. A case contributes to the false positive rate (FPR) if it has GT-negative pixels, and to precision if it has predicted positives. Pooled rates give equal weight to each pixel. We also report correlation (CC) and structural similarity (SSIM). Our shared SSIM evaluator uses native mV maps, an $11\times11$ Gaussian window with $\sigma=1.5$, and a fixed \texttt{data\_range=1}~mV for every method.

The adapted baselines use the same feature types, splits, and evaluation grids. Each retains its own input processing. WACA-UNet applies per-map min--max scaling to geometric features and training-fitted z-scores to current, HIRD, and resistance. For CG-iAFFUNet, we apply the Stage-II network directly to the 23 input maps.
\label{sec:dataset-end}

\section{Experimental Results}\label{sec:results}
\begin{figure*}[t]
\centering
\safeincludegraphics[width=\textwidth]{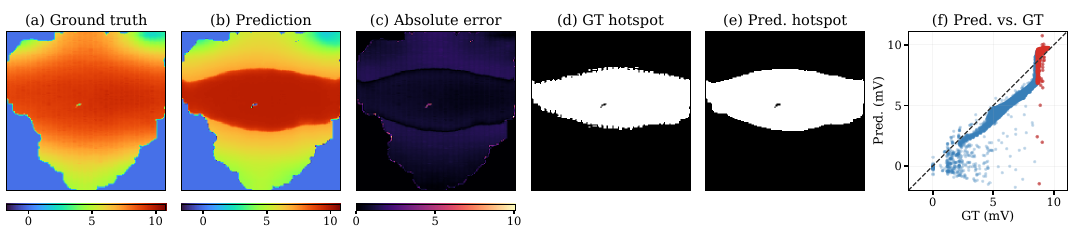}{Qualitative prediction, hotspot masks, and scatter plot for 3-nm case 8036.}
\caption{Prediction on 3-nm configuration 8036 using the 5-nm model. The prediction and GT maps share a scale in mV. Both hotspot masks use $0.90\max V^{\mathrm{GT}}$. The scatter plot highlights GT hotspots in red and shows the identity line.}
\label{fig:qualitative}
\end{figure*}
\subsection{Transfer within Known Circuit Families}
Across three training seeds, MNS-Net achieves $2.023\pm0.059$~mV MAE and $0.850\pm0.007$ hotspot F1 on the 59 configurations (mean $\pm$ sample standard deviation). Its mean MAE is 42.5\% lower than that of WACA-UNet, the strongest baseline on whole-grid MAE. Its mean F1 exceeds that of CFIRSTNET, the strongest baseline on F1, by 15.9 percentage points (0.85023 versus 0.69169). Table~\ref{tab:prediction_results}(A) reports one run per baseline and the MNS-Net run (seed 2300) used for the diagnostics.
\begin{table}[t]
\caption{Cross-node and within-node prediction.}
\label{tab:prediction_results}
\centering\fontsize{8}{9.5}\selectfont
\setlength{\tabcolsep}{3pt}
\begingroup\setlength{\tabcolsep}{2pt}
\begin{tabular}{@{}lrrrrrr@{}}
\toprule
\textit{A. $5\to3$ nm} & \multicolumn{4}{c}{Accuracy} & \multicolumn{2}{c}{Latency (ms)}\\
Model & MAE $\downarrow$ & F1 $\uparrow$ & CC $\uparrow$ & SSIM $\uparrow$ & Forward & Native\\
\midrule
IREDGe (adapted) & 3.702 & 0.487 & 0.832 & 0.374 & 1.61 & 18.02\\
AttnU-Net (adapted) & 4.266 & 0.663 & 0.766 & 0.470 & 4.90 & 21.73\\
CFIRSTNET (adapted) & 3.628 & 0.692 & 0.842 & 0.450 & 11.84 & 28.98\\
CG-iAFFUNet (Stage II) & 6.002 & 0.482 & 0.482 & 0.267 & 9.53 & 26.25\\
WACA-UNet (adapted) & 3.520 & 0.598 & 0.898 & 0.318 & 33.96 & 50.85\\
\textbf{MNS-Net} & 1.975 & 0.858 & 0.930 & 0.746 & 28.06 & 45.14\\
\bottomrule\end{tabular}\endgroup
\par\smallskip
\begin{tabular}{@{}lrrrr@{}}
\toprule
\textit{B. $5\to5$ nm} & MAE $\downarrow$ & F1 $\uparrow$ & CC $\uparrow$ & SSIM $\uparrow$\\
\midrule
IREDGe (adapted) & 1.120 & 0.685 & 0.879 & 0.428\\
AttnU-Net (adapted) & 1.706 & 0.648 & 0.888 & 0.383\\
CFIRSTNET (adapted) & 1.489 & 0.737 & 0.912 & 0.502\\
CG-iAFFUNet (Stage II) & 4.392 & 0.567 & 0.647 & 0.201\\
WACA-UNet (adapted) & 0.947 & 0.846 & 0.887 & 0.500\\
\textbf{MNS-Net} & 0.661 & 0.894 & 0.960 & 0.740\\
\bottomrule\end{tabular}
\par\smallskip
\begin{tabular}{@{}lrrrr@{}}
\toprule
\textit{C. Attention} & \multicolumn{2}{c}{$5\to3$ nm} & \multicolumn{2}{c}{$5\to5$ nm}\\
 & MAE $\downarrow$ & F1 $\uparrow$ & MAE $\downarrow$ & F1 $\uparrow$\\
\midrule
\textbf{MNS-Net} & 1.975 & 0.858 & 0.661 & 0.894\\
+ AG & 1.908 & 0.833 & 0.653 & 0.898\\
+ CBAM + AG & 2.040 & 0.844 & 0.643 & 0.908\\
+ WACA-CBAM & 2.042 & 0.849 & 0.657 & 0.905\\
+ WACA-CBAM + AG & 1.995 & 0.847 & 0.650 & 0.913\\
\bottomrule\end{tabular}
\par\smallskip
\begin{minipage}{\columnwidth}\fontsize{7.5}{9}\selectfont
MAE is in mV. Panel A uses MNS-Net seed 2300 and reports RTX A6000 latency in ms (Section~\ref{sec:runtime}). AG denotes an attention gate and CBAM a convolutional block attention module. Transfer uses 1,460 training and 29 validation cases at 5~nm and 59 configurations of 12 layouts at 3~nm. The within-node split is 1,321/10/14 (train/validation/test).
\end{minipage}
\end{table}

On VM256 (30 cases) and JPEG (29), mean MAE is 1.463 and 2.504~mV and mean F1 is 0.841 and 0.876, respectively. Across 12 layouts, mean MAE spans 1.135--3.533~mV. Figure~\ref{fig:qualitative} shows voltage scatter for a case with 0.962 F1.

\begin{figure}[tbp]
\centering
\safeincludegraphics[width=\columnwidth]{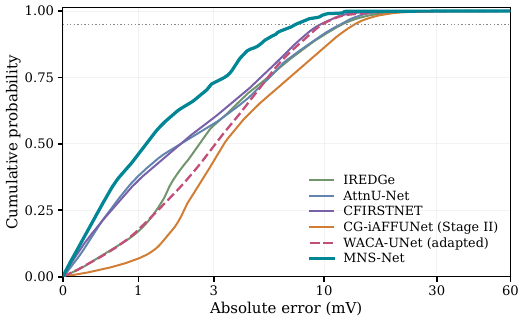}{Active-region absolute error CDF across 59 3-nm cases.}
\caption{Cumulative distribution of absolute error in the active region. Each of the 59 cases contributes equal weight. The horizontal axis uses $\log(1+|e|/\mathrm{mV})$ spacing with ticks in mV.}
\label{fig:active_cdf}
\end{figure}
Active-region errors (mean and 95th percentile, in mV) are 2.180 and 7.498 for MNS-Net, 3.205 and 9.661 for CFIRSTNET, and 3.880 and 9.837 for WACA-UNet (Fig.~\ref{fig:active_cdf}). The WACA-UNet curve uses its saved Table~\ref{tab:prediction_results} checkpoint.

\subsection{Within-Node Prediction}
On 14 held-out 5-nm configurations, the separately trained MNS-Net achieves 0.661~mV MAE and 0.894 F1 (Table~\ref{tab:prediction_results}(B)). AG~\cite{oktay2018attention} filters skip features using decoder context, and CBAM~\cite{woo2018cbam} weights channels and spatial locations. Together they yield 0.643~mV MAE and 0.908 F1 at 5~nm but reduce 3-nm F1 from 0.858 to 0.844. With AG alone, 3-nm MAE falls from 1.975 to 1.908~mV even as hotspot mask overlap declines (F1 0.833). All four attention variants, including WACA-CBAM~\cite{seo2025waca}, improved both metrics at 5~nm and fell below the base model on 3-nm hotspot F1 (panel C).

\begin{table}[htbp]
\caption{Exploratory within-node results on the 45-nm ICCAD-2023 real circuits.}
\label{tab:public45}
\centering
\fontsize{8}{9.5}\selectfont
\setlength{\tabcolsep}{4pt}
\begin{tabular}{@{}lrr@{}}
\toprule
Method & MAE (mV) $\downarrow$ & F1 $\uparrow$\\
\midrule
IREDGe~\cite{chhabria2021iredge} & 0.4566 & 0.082\\
ICCAD-2023 winner~\cite{liu2024cfirstnet} & 0.1347 & 0.455\\
CFIRSTNET~\cite{liu2024cfirstnet} & 0.0533 & 0.723\\
CG-iAFFUNet (full)~\cite{liu2024cgiaff} & 0.0691 & 0.737\\
WACA-UNet~\cite{seo2025waca} & 0.0524 & 0.778\\
\midrule
MNS-Net & 0.1006 & 0.7294\\
\bottomrule
\end{tabular}
\par\smallskip
\begin{minipage}{\columnwidth}\fontsize{7.5}{9}\selectfont
Literature values follow the source protocols. Liu et al.~\cite[Table~2]{liu2024cfirstnet} report the first three rows. We selected MNS-Net checkpoints by F1 on ten real validation cases and the reported configuration by F1 on ten real test cases.
\end{minipage}
\end{table}

At 45~nm, MNS-Net trails WACA-UNet on both metrics (Table~\ref{tab:public45}). We trained MNS-Net separately on 2,000 BeGAN and 100 ICCAD synthetic cases~\cite{chhabria2021began,kadagala2023contest}. Our 25-channel input omits the current map, so we used the full-die mean. Lanczos interpolation restores the $384^2$ predictions. Test hotspots cover 0.168\% of the die on average. The mean peak-to-mean ratio is 2.58 in validation and 3.26 in testing. For the substitution tests, a separate checkpoint selected by validation MAE yielded 0.0824~mV MAE and 0.7467 F1 on the same test cases. Replacing its estimated mean with the GT mean gave 0.0635~mV MAE and 0.7332 F1. Substituting the GT relative map at the estimated mean raised F1 to 0.8316. Improving the relative map is therefore a priority for detecting narrow hotspots on the native grid.

\subsection{Ablation Studies}
\subsubsection{Separating the mean from the map}
In Table~\ref{tab:retrained}(A), the direct and factorized models use the same ConvNeXtV2 backbone, heads, training-normalized inputs, and voltage loss. Each control was trained for 500 epochs and selected by source-validation F1. Predicting the mean and relative map separately reduces MAE from 2.889 to 1.761~mV (39.1\%). We resampled six base layouts per family with replacement, keeping all supply configurations of each sampled layout together. Across 20,000 paired bootstrap draws, the 95\% interval for the MAE difference is $[-1.490,-0.808]$~mV. The corresponding F1 interval, $[-0.029,0.073]$, spans zero. The clearest gain from factorization is in voltage accuracy.
\begin{table}[t]
\caption{Source-trained controls evaluated at 3 nm.}
\label{tab:retrained}
\centering
\fontsize{8}{9.5}\selectfont
\setlength{\tabcolsep}{4pt}
\begin{tabular}{@{}lrr@{}}
\toprule
Control & MAE $\downarrow$ & F1 $\uparrow$\\
\midrule
\multicolumn{3}{@{}l}{\textit{A. Output: common inputs/voltage loss}}\\
Direct voltage & 2.889 & 0.691\\
Estimated mean $\times$ unit map & 1.761 & 0.713\\
\midrule
\multicolumn{3}{@{}l}{\textit{B. Input/Plateau: common voltage loss}}\\
Training-normalized / Off & 2.725 & 0.576\\
Training-normalized / On & 2.092 & 0.655\\
Chip-relative / Off & 1.636 & 0.793\\
Chip-relative / On & 1.745 & 0.800\\
\midrule
\multicolumn{3}{@{}l}{\textit{C. Spatial supervision: same inference}}\\
GT-mean-matched & 1.970 & 0.848\\
Estimated-mean-coupled & 2.030 & 0.828\\
\bottomrule
\end{tabular}
\par\smallskip
\begin{minipage}{\columnwidth}\fontsize{7.5}{9}\selectfont
MAE: mV. 5-nm-Val-F1 selection throughout. Panels are separate controlled experiments, not cumulative ablations of the final checkpoint.
\end{minipage}
\end{table}

\subsubsection{Relative inputs and GT-mean supervision}
With output factorization fixed (panel B), chip-relative inputs improve MAE and F1 both before and after Plateau. Before Plateau, MAE falls from 2.725 to 1.636~mV and F1 rises from 0.576 to 0.793. Within-chip contrasts thus improve transfer even without hotspot refinement.

Both models in panel C use the estimated mean at inference. A unit-mean map cannot absorb scalar error, so using the GT mean during training lets the spatial predictor fit the pattern directly. This lowers MAE from 2.030 to 1.970~mV and raises F1 from 0.828 to 0.848.

\subsubsection{Contributions of the scale and spatial paths}
Table~\ref{tab:diagnostics} holds the learned map fixed and changes its voltage scale. Correcting the HIRD mean by regression reduces active-mean MAE from 5.495 to 1.381~mV and whole-map MAE from 5.200 to 1.975~mV. F1 rises from 0.668 to 0.858 because the applied scale determines which pixels cross the voltage threshold. Fixed-anchor Ridge comes close to the ensemble, so most of this gain comes from correcting the reference mean.
\begin{table}[t]
\caption{Scale-estimator substitution with the normalized-map predictor fixed.}
\label{tab:diagnostics}
\centering
\fontsize{8}{9.5}\selectfont
\setlength{\tabcolsep}{4pt}
\begin{tabular}{@{}lrrr@{}}
\toprule
Estimator & $\mu$ MAE $\downarrow$ & Map MAE $\downarrow$ & F1 $\uparrow$\\
\midrule
Training-mean constant & 10.807 & 9.589 & 0.168\\
HIRD anchor & 5.495 & 5.200 & 0.668\\
Free-anchor Ridge & 1.662 & 2.063 & 0.814\\
Fixed-anchor Ridge & 1.538 & 2.028 & 0.858\\
HIRD ensemble & 1.381 & 1.975 & 0.858\\
\bottomrule
\end{tabular}
\par\smallskip
\begin{minipage}{\columnwidth}\fontsize{7.5}{9}\selectfont
MAE: mV. $\mu$: active $256^2$-grid mean; map: full native grid. Training-fitted regressors; CNN fixed. Minor differences from Table~\ref{tab:prediction_results} reflect diagnostic evaluation.
\end{minipage}
\end{table}

At the same estimated mean, we compare the learned map with normalized HIRD, $\Pone(H_{\mathrm{sum}}+10^{-6})$. Both use the same mask, stabilizer, $256^2$ grid, bicubic restoration, and unclipped outputs. HIRD gives 6.608~mV MAE, 0.548 F1, 0.639 CC, and 0.284 SSIM. Learning the spatial map lowers MAE by 79.5\% before Plateau (1.351~mV) and 70.1\% after Plateau (1.975~mV).

Under the same model-grid masking and normalization, WACA-UNet gives 3.473~mV MAE and 0.600 F1 with its own mean, and 2.457~mV and 0.740 with the MNS-Net mean. At this shared scale, MNS-Net has 19.6\% lower MAE. With the GT active-region mean, the restored MNS-Net map gives 1.655~mV MAE and 0.875 F1.

\subsubsection{Choosing a readout}
Adding Hotspot and Peak to Base improves relative-hotspot recall with little change in MAE (Table~\ref{tab:head_readouts}). Plateau further raises F1 from 0.750 to 0.858 at a 46.2\% increase in whole-grid MAE (1.351 to 1.975~mV). After bicubic restoration, 0.771\% of predictions were negative. Clipping them to zero reduced MAE to 1.967~mV with F1 unchanged.
\begin{table}[t]
\caption{Stage-wise prediction with fixed trained weights.}
\label{tab:head_readouts}
\centering
\fontsize{8}{9.5}\selectfont
\setlength{\tabcolsep}{4pt}
\begin{tabular}{@{}lrrrr@{}}
\toprule
Readout & MAE $\downarrow$ & Precision $\uparrow$ & Recall $\uparrow$ & F1 $\uparrow$\\
\midrule
Base & \textbf{1.348} & 0.753 & 0.800 & 0.671\\
\makecell[l]{Base + Hotspot/Peak\\(pre-Plateau)} & 1.351 & 0.758 & 0.887 & 0.750\\
Full + Plateau & 1.975 & \textbf{0.849} & \textbf{0.919} & \textbf{0.858}\\
\bottomrule
\end{tabular}
\par\smallskip
\begin{minipage}{\columnwidth}\fontsize{7.5}{9}\selectfont
MAE: mV. Same trained MNS-Net, estimated mean and 59 native-grid 3-nm cases at all stages. Metrics are case means. No retraining; these are intermediate outputs of one model, not independently trained head-removal variants.
\end{minipage}
\end{table}

At each fixed threshold, we average recall over cases with GT violations. Applying Plateau lowers mean recall from 0.988 to 0.976 at 7~mV (39 cases), from 0.985 to 0.945 at 14~mV (34), from 0.958 to 0.905 at 21~mV (25), and from 0.796 to 0.728 at 35~mV (8). Plateau lowers the case-averaged FPR at the first three thresholds. When pixels are pooled across cases, FPR falls only at 21~mV. Mean voltage shortfall on violating pixels grows at 7--21~mV. At 35~mV the 95\% layout-bootstrap interval for the difference includes zero. The mean of the per-case 95th-percentile shortfalls grows at all four thresholds.

\subsection{Inference Latency}\label{sec:runtime}
MNS-Net took 28.06~ms per GPU-resident forward pass and 45.14~ms per native map (Table~\ref{tab:prediction_results}(A)). Native timing includes preprocessing, transfers, inference, and bicubic restoration from CPU input to CPU output. Both exclude feature generation and disk I/O. We timed single cases on an RTX A6000 (one Xeon Gold 6248R thread, PyTorch 2.6, FP32, TF32 off). Each of five passes used ten warm-ups per model and timing path. We synchronized each call and report the median of 59 case medians. WACA-UNet, the lowest-MAE baseline, took 50.85~ms per native map. The four faster baselines (18.02--28.98~ms) had higher MAE than MNS-Net.

\section{Conclusion}\label{sec:conclusion}
Mean IR drop can shift across nodes even when spatial patterns persist. MNS-Net's source-trained regressor corrects HIRD to estimate the active-region mean. Its spatial network predicts local drops as multiples of that mean. Unit-mean normalization preserves this scale during hotspot refinement on the model grid. The 5-nm predictor transferred to 3-nm layouts of VM256 and JPEG without refitting.

Plateau improved relative-hotspot detection, while the pre-Plateau map had higher recall at all four fixed thresholds. We inspected the 3-nm results during development. An independent test should fix the predictor and output rule before evaluating new layouts from both families, then measure how often violations are missed and by how much voltage drop is underestimated at documented design limits.

\section*{Acknowledgment}

This work was supported in part by the Institute of
Information \& Communications Technology Planning \&
Evaluation (IITP) grant funded by the Korea government
(MSIT) (RS-2026-25547954), in part by the Ministry of
Trade, Industry and Energy (MOTIE), Korea
(RS-2023-00236772, ACiM), and in part by Samsung
Electronics Co., Ltd. (IO260211-15567-01).

\section*{Content Generated by AI}
We used OpenAI Codex (GPT-6) to draft and revise portions of the abstract and Sections I, III, V, and VI, and to assist with the frozen-model evaluation and latency analysis in Section V.

\bibliographystyle{IEEEtran}
\bibliography{references}
\end{document}